\documentclass[10pt,conference,letterpaper]{IEEEtran}
\IEEEoverridecommandlockouts
\usepackage{cite}
\usepackage{amsmath,amssymb,amsfonts}
\usepackage{graphicx}
\usepackage{textcomp}
\usepackage{booktabs}
\usepackage{multirow}
\usepackage{algorithm}
\usepackage{algpseudocode}
\usepackage{pifont}
\usepackage{enumitem}

\usepackage{xcolor}
\def\BibTeX{{\rm B\kern-.05em{\sc i\kern-.025em b}\kern-.08em
    T\kern-.1667em\lower.7ex\hbox{E}\kern-.125emX}}
\begin{document}

\title{Two Birds, One Pass: Unified Prefill and Decode Routing for PD-Disaggregated LLM Serving}

\author{Tiancheng Zhang, Yunfeng Zhao, Cheng Zhang and Xiaofei Wang

\thanks{Corresponding author: Yunfeng Zhao.}
\thanks{Tiancheng~Zhang,~Yunfeng~Zhao, and ~Xiaofei~Wang are with the College of Intelligence and Computing, Tianjin University, Tianjin 300072, China. E-mail: \{tianchengzhang, yfzhao97, xiaofeiwang\}@tju.edu.cn}

\thanks{Cheng Zhang is with the Faculty of Digital Economics and Managements, Tianjin University of Finance and Economics, Tianjin 300222, China. E-mail: zhangcheng@tjufe.edu.cn}}

\maketitle

\begin{abstract}
Distributed large language model (LLM) serving increasingly adopts prefill--decode (PD) disaggregation, where prefill and decode phases are
provisioned on separate instances. However, efficient routing remains challenging: prefill routing must balance KV-cache reuse and load distribution,
while decode routing must handle unpredictable generation demands under limited memory capacity. We present \textbf{Prism}, a unified routing framework for PD-disaggregated LLM serving that derives two complementary routing signals from a single lightweight prefill-only forward pass. The pass extracts semantic representations for prefill routing and predicts output lengths for decode scheduling. Prism introduces a semantic-aware prefill router that maintains compact instance representations to jointly optimize cache affinity and load balance. It further develops a length-aware decode router that leverages
predicted generation demands for memory-aware request placement across heterogeneous decoder instances, mitigating decode congestion. We evaluate Prism with two LLMs, two workloads, and three routing baselines. Compared with prefix-aware baselines, Prism significantly reduces routing overhead while maintaining effective KV-cache reuse. Under high-load serving scenarios, Prism reduces E2E P99 latency by up to $95.7\%$ compared with existing routing approaches.

\end{abstract}


\section{Introduction}
\label{sec:intro}
Large language models (LLMs) have evolved from interactive chat assistants into a computational backbone for a growing range of applications~\cite{li2024llmserving}. This pressure is already evident in production: a global cloud platform
processed billions of requests over four months using tens of thousands of
GPUs across dozens of regions~\cite{xiang2026servegen}. LLM-powered agents further amplify this demand by repeatedly invoking LLMs and external tools over long interaction horizons. Consequently, modern LLM serving systems increasingly scale out across distributed accelerator clusters~\cite{liu2025mell,OnlineContext}.


A prominent architecture for distributed LLM serving is prefill--decode (PD) disaggregation~\cite{zhong2024distserve,patel2024splitwise}, which separates the compute-bound prefill phase from the memory-bound decode phase and executes them on dedicated instance pools. At scale, both pools contain multiple prefill instances (prefillers) and decode instances
(decoders), respectively, with distinct cache states, memory availability, and runtime loads. Each request must be steered to a prefiller and then to a decoder, forming a two-stage, stateful traffic-steering problem over dynamically changing cluster resources, beyond the scope of intra-instance optimizations~\cite{kwon2023vllm,yu2022orca}. The two stages impose distinct routing objectives: prefill routing must exploit reusable KV caches without creating load hotspots, whereas decode routing must account for unknown generation demand, dynamic workload, and memory pressure throughout generation.


\begin{figure}
    \centering
    \includegraphics[width=1\linewidth]{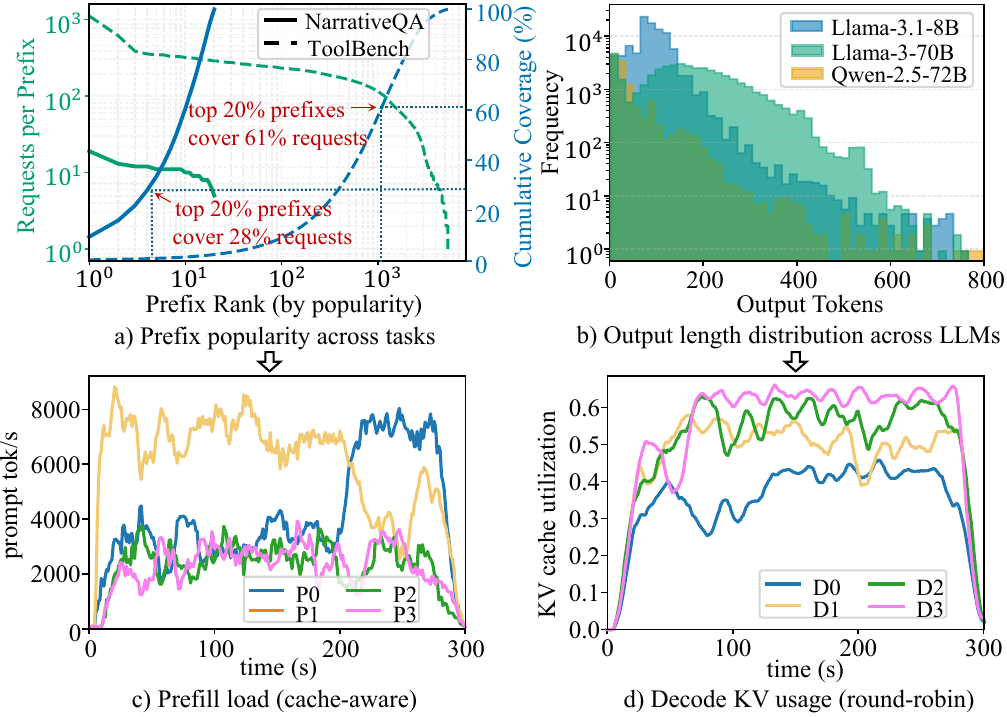}
    \caption{Workload skew in PD-disaggregated serving. (a) Prefix popularity in ToolBench~\cite{qin2024toolllm} and NarrativeQA (LongBench~\cite{bai2024longbench}). (b) Output length distributions of three LLMs from one-day production traffic~\cite{zhang2026fineserve}, truncated at 800 tokens. (c)--(d) Prefill and decode load imbalance on our 8$\times$A100
Llama-3.1-8B testbed under a 40\,req/s Poisson replay of ToolBench, using SGLang cache-aware routing and round-robin dispatch, respectively.}
    \label{fig:introduction}
\end{figure}

\textbf{Prefill: cache affinity versus load balance.}
Prefix reuse reduces redundant prefill computation and improves time to first token (TTFT), but cache affinity can concentrate traffic on a few prefillers. This tension is exacerbated by skewed prefix popularity: as shown in Fig.~\ref{fig:introduction}(a), the top 20\% of prefixes account for 61\% of requests. Consequently, the busiest prefiller sustains roughly $4\times$ the load of the least-loaded one for extended periods (Fig.~\ref{fig:introduction}(c)). Existing routers address this trade-off only coarsely. The vLLM production stack~\cite{vllmprodstack} provides no explicit load control, while SGLang~\cite{zheng2024sglang} uses
a fixed threshold to switch between cache affinity and load
balancing. Preble~\cite{srivatsa2025preble} estimates recomputation and generation costs, but targets monolithic replicas rather than independent routing across PD-disaggregated pools. Moreover, these systems rely on explicit prefix indexes whose state and lookup overhead grow with prefix diversity, potentially bottlenecking the gateway under massive request volumes.


\textbf{Decode: avoiding congestion under unknown output lengths.}
Unlike prefill, decoding is an iterative, memory-bound process where each request remains on a decoder throughout generation and continuously expands its KV cache. However, the final output length is unknown at placement time and varies widely across requests and models (Fig.~\ref{fig:introduction}(b)). This uncertainty makes inter-decoder placement challenging: assigning requests without considering their future generation demand can overload individual decoders, causing queue buildup and costly preemption or swapping that increase  time per output token (TPOT). Stateless policies such as round-robin (RR) balance request counts but not future generation demand, resulting in highly skewed KV cache utilization across decoders (Fig.~\ref{fig:introduction}(d)). Existing length-aware methods such as $S^{3}$~\cite{jin2023s3}, PO-IT~\cite{zheng2023rlp}, and Ranking~\cite{fu2024ltr} mainly optimize
intra-decoder request ordering to mitigate head-of-line (HOL) blocking, rather than inter-decoder placement. Moreover, aggressively prioritizing short requests within a decoder can starve long requests and waste computation when preemption triggers recomputation. 


To address these two routing challenges, we design \textbf{Prism}, a unified routing framework for PD-disaggregated LLM serving. Prism places a lightweight LLM at the cluster ingress and performs a single prefill-only forward pass, whose final-layer hidden states provide both routing signals. Specifically, Prism aggregates the token states into a semantic representation and employs a \emph{semantic-aware prefill router} that uses semantic proximity to preserve cache locality while preventing load concentration with compact routing state, leaving actual prefix matching and KV reuse to the underlying serving engine. From the final-token state of the same pass, a lightweight prediction head estimates the output length, enabling a \emph{length-aware decode router} to match generation demand with decoder memory availability and runtime workload. Within each decoder, Prism further applies an \emph{Aged Shortest-Remaining-Length First} (A-SRLF) to mitigate HOL blocking and starvation while limiting preemption-induced recomputation. Reusing the same forward pass avoids separate auxiliary-model invocations and amortizes the ingress inference overhead across both routing decisions. Across two models and two workloads, Prism reduces E2E P99 latency by up to 73.5\%, 94.7\%, and 95.7\% compared with SGLang, vLLM, and Preble-PD, respectively.

Our main contributions are as follows:
\begin{itemize}[leftmargin=*]

\item We present Prism, a unified routing framework for
PD-disaggregated LLM serving. Prism extracts semantic and output-length signals from a single lightweight prefill-only forward pass, enabling coordinated prefill and decode routing with amortized inference overhead.

\item At the prefill stage, a \emph{semantic-aware prefill router} jointly balances cache locality and worker load through compact semantic routing state, avoiding the scalability limitations of prefix-dependent routing structures.

\item For decode, the \emph{length-aware decode router} uses predicted output length and decoder runtime states for inter-decoder placement, together with A-SRLF for intra-decoder scheduling, reducing queue buildup and costly preemption.
\end{itemize}

\section{Related Work}
\textbf{LLM Serving and PD Disaggregation. }
Modern LLM serving systems optimize batching, memory management, and parallel execution. Orca~\cite{yu2022orca} introduces iteration-level continuous batching, while vLLM~\cite{kwon2023vllm} improves KV cache utilization through PagedAttention. Other systems exploit model parallelism and runtime adaptation
to handle large-scale workloads~\cite{deepspeedmii,li2023alpaserve,
miao2024spotserve,wu2024fastserve,sun2024llumnix}. Recently, PD disaggregation has emerged as a promising architecture. DistServe~\cite{zhong2024distserve}
separates prefill and decode resources to improve SLO attainment, while Mooncake~\cite{qin2025mooncake} further explores disaggregated KV cache
management. Subsequent works study resource allocation, elasticity, and KV transfer under disaggregated execution~\cite{hu2024inference,arrow2025,
tokenlake2025}, and the architecture has been adopted by production serving platforms~\cite{dynamo,llmd}. 

\textbf{Cache-Aware Routing. }To exploit shared prompt prefixes across instances, existing systems maintain prefix-level routing structures and direct requests to workers with matching cached states. Representative systems include SGLang~\cite{zheng2024sglang},
the vLLM production stack~\cite{vllmprodstack}, and Preble~\cite{srivatsa2025preble}. However, this prefix-index paradigm faces two challenges at scale. First, routing state and
lookup overhead grow with prefix diversity and may become a bottleneck under large request volumes. Second, cache affinity can conflict with load balancing. SGLang switches
between cache-aware and load-balancing policies using a fixed request-count
threshold, vLLM lacks explicit load control, and Preble targets monolithic
replicas rather than independent routing across PD-disaggregated pools. In
contrast, our approach replaces explicit prefix indexes with a constant-size
semantic representation for each prefiller.

\textbf{Length-Aware Scheduling. }
Because output length is unknown at arrival, several efforts explore predicting it to guide scheduling. $S^3$~\cite{jin2023s3} groups requests into length buckets, PO-IT~\cite{zheng2023rlp} uses an auxiliary LLM for length estimation, and Ranking~\cite{fu2024ltr} learns only the relative request order; others refine
predictions online or model length as a distribution~\cite{shahout2025trail, choi2025elis, zheng2026tie, wang2026robustlength}. These efforts, however, optimize intra-decoder ordering and typically incur separate prediction overhead. More recently, MAPS~\cite{zhang2026maps} predicts output length for memory-aware scheduling in disaggregated serving, but requires device-side participation. In contrast, Prism derives both output length estimates and semantic routing signals from a single lightweight prefill-only forward pass at the cluster ingress, amortizing the inference overhead across prefill and decode routing.

\section{System Model and Problem Formulation}
\label{sec:system_model}

\textbf{Serving Architecture. } We consider scheduling in a PD-disaggregated LLM serving cluster, where the
compute-bound prefill and memory-bound decode phases run on separate,
independently scaled instance pools. Each request therefore requires two
cluster-level scheduling decisions: selecting a prefiller for prompt processing
and selecting a decoder for subsequent token generation. The two stages have
distinct bottlenecks: prefill routing is governed by prefix-cache reuse and
prefiller workload, which affect TTFT, whereas decode routing is governed by
decoder memory availability and queued generation workload, which determine
TPOT. We model the two stages separately and then formulate a joint end-to-end (E2E) latency minimization objective.

Let $\mathcal{R}$ denote the incoming request stream. Each request
$R_i\in\mathcal{R}$ contains a prompt $x_i$ with $p_i$ tokens and generates
$o_i$ output tokens. The prefill and decode pools,
$\mathcal{P}=\{P_1,\dots,P_M\}$ and
$\mathcal{D}=\{D_1,\dots,D_N\}$, are provisioned independently. Each prefiller
maintains a local KV cache of previously processed prompts, while each decoder
maintains an active decoding set, a waiting queue, and a KV cache capacity
$\bar{C}_n^D$. We consider heterogeneous decoder capacities due to elastic
scaling and resource co-location
~\cite{miao2024spotserve,bros,liu2025mell}. Therefore, the available
capacity for a new request is $C_n^D(t)\leq\bar{C}_n^D$. The scheduler selects a prefiller assignment $a_i^P\in\mathcal{P}$ and a decoder assignment
$a_i^D\in\mathcal{D}$ for each request.

\textbf{Prefill-Side Routing Model. }
For request $R_i$ and prefiller $P_m$, let
$\rho_{i,m}\in[0,1]$ denote the fraction of prompt KV cache that can be reused
at $P_m$. The remaining $(1-\rho_{i,m})p_i$ tokens require new prefill
computation. A larger $\rho_{i,m}$ reduces redundant computation, but greedily
routing requests to the highest-reuse prefiller may concentrate traffic on a
small subset of workers and increase queueing delay. 


The routing process itself also contributes to latency. Let
$T_i^{\mathrm{route},P}$ denote the per-request routing overhead, including
state lookup and decision computation. The TTFT of request $R_i$ is decomposed
as

\begin{equation}
    T_i^{\mathrm{TTFT}}
    =
    T_i^{\mathrm{route},P}
    + T_i^{\mathrm{queue},P}
    + T_i^{\mathrm{comp},P}
    + T_i^{\mathrm{transfer}}
    + T_i^{\mathrm{first}},
    \label{eq:ttft_decomposition}
\end{equation}
where the terms represent routing overhead, waiting time at the selected
prefiller, prefill computation, KV cache transfer, and decoder scheduling plus
first-token generation time, respectively. Therefore, TTFT is jointly affected
by cache reuse, prefiller contention, and routing overhead.

\textbf{Decode-Side Routing Model. }
After prefill, each request and its KV cache are assigned to a decoder. Unlike prefill, decoding is iterative and occupies decoder resources throughout generation, making decoder-side latency depend on both KV cache availability and runtime execution contention. Let $C_n^{D}(t)$ denote the available KV cache capacity of decoder $D_n$, and let $B_i$ denote the KV cache capacity
required by request $R_i$. If $B_i>C_n^{D}(t)$, the request cannot be directly
admitted and may wait, trigger KV cache preemption, or incur swapping overhead,
all of which increase generation latency.

Besides memory pressure, decoder contention is also determined by the remaining
generation workload. Since requests have highly variable output lengths, the
number of queued requests does not accurately reflect the amount of future
decoder computation: a single long-generation request may occupy a decoder
longer than many short requests. Let $\mathcal{Q}_n^{D}(t)$ denote the active and
waiting requests on decoder $D_n$. Its remaining generation workload is

\begin{equation}
    W_n^{D}(t)
    =
    \sum_{R_j\in\mathcal{Q}_n^{D}(t)}
    o_j^{\mathrm{rem}},
    \label{eq:decoder_workload}
\end{equation}
where $o_j^{\mathrm{rem}}$ denotes the remaining output tokens of request
$R_j$. A larger $W_n^{D}(t)$ indicates more pending work and longer waits for newly assigned requests. Therefore, decoder routing must
jointly consider memory feasibility and generation workload.

\textbf{End-to-End Optimization Objective. }
Following prior works~\cite{kwon2023vllm,zhong2024distserve},
we define the E2E latency of request $R_i$ as

\begin{equation}
T_i^{\mathrm{E2E}}
=
T_i^{\mathrm{TTFT}}
+
(o_i-1)T_i^{\mathrm{TPOT}} .
\end{equation}
Given the request stream $\mathcal{R}$, the scheduler determines the prefill
and decode assignments to minimize the E2E latency:

\begin{equation}
\begin{aligned}
    \underset{
        \{a_i^{P},a_i^{D}\}_{R_i\in\mathcal{R}}
    }{\operatorname{minimize}}
    \quad &
    \frac{1}{|\mathcal{R}|}
    \sum_{R_i\in\mathcal{R}}
    T_i^{\mathrm{E2E}}
    \\
    \operatorname{s.t.}
    \quad &
    a_i^{P}\in\mathcal{P},
    \quad
    a_i^{D}\in\mathcal{D},
    \\
    &
    B_i \leq C_{a_i^{D}}^{D}(t),
    \qquad
    \forall R_i\in\mathcal{R}.
    \label{eq:global_objective}
\end{aligned}
\end{equation}

The capacity constraint requires the selected decoder to have sufficient
available KV cache capacity for immediate admission. In practice, when no
decoder satisfies this constraint, the request may wait or trigger preemption or swapping. This formulation corresponds to a capacitated parallel-machine scheduling
problem with heterogeneous and time-varying machine capacities, which is
NP-hard in general~\cite{pinedo2016scheduling}. Moreover, LLM serving introduces
additional online challenges: the output length is unknown when a request
arrives, routing decisions must be made within strict gateway latency budgets,
and decoder states evolve continuously during generation. Therefore, solving
Eq.~\eqref{eq:global_objective} exactly is impractical in online serving.
Instead, Prism exploits the PD-disaggregated architecture and decomposes the
problem into two lightweight routing policies. SPR approximates the prefill-side
objective by balancing cache reuse and prefiller contention, while LDR
approximates the decode-side objective by matching predicted generation demand
with decoder memory availability and queued workload.

\section{Methodology}

\begin{figure}
    \centering
    \includegraphics[width=1\linewidth]{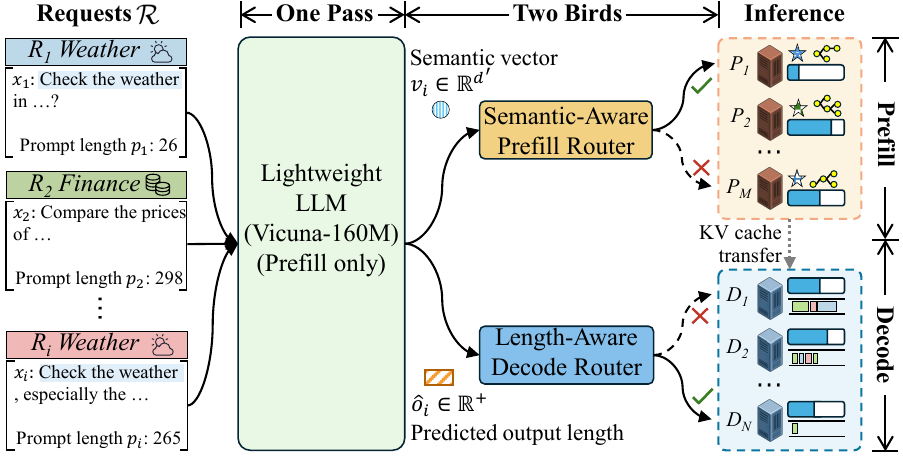}
    \caption{Overview of Prism for PD-disaggregated LLM serving. Prism uses one lightweight prefill only pass to derive semantic and length signals, which guide prefill and decode routing, respectively.}
    \label{fig:overview}
    
\end{figure}

\textbf{Overview. }
We present Prism, a unified routing framework for PD-disaggregated LLM serving. As shown in Fig.~\ref{fig:overview}, real-world LLM requests exhibit
diverse semantics and generation lengths, creating distinct challenges for prefill and decode stages. Prism follows a \emph{one-pass, two-birds} design: a single prefill-only forward pass of a lightweight LLM (Vicuna-160M~\cite{chiang2023vicuna}) derives two complementary scheduling signals. The resulting semantic representation enables the \emph{semantic-aware prefill router} (SPR) to exploit semantic affinity while
balancing prefiller load, whereas the predicted output length enables the
\emph{length-aware decode router} (LDR) to select decoders with sufficient KV cache
capacity and balanced decoding workload. Together, these two online routing
decisions address the distinct bottlenecks of prefill and decode stages and
jointly optimize the E2E latency objective in Eq.~\eqref{eq:global_objective}.


\subsection{Semantic-Aware Prefill Router} \label{sec:semantic-routing}
\begin{figure}
    \centering
    \includegraphics[width=1\linewidth]{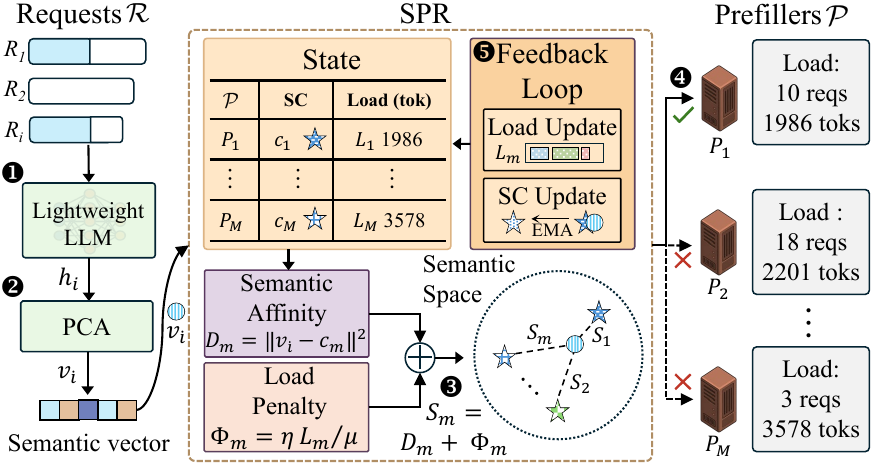}
    \caption{Overview of Semantic-Aware Prefill Router (SPR).}
    \label{fig:sr}
\end{figure}

The goal of SPR is to route each
incoming request to a prefiller where its prefix cache is likely to be reused,
while avoiding persistent load imbalance across workers. Unlike prefix-tree-based routers that maintain request-level prefix states, SPR represents each prefiller using a compact fixed-dimensional semantic state in a continuous embedding space. As shown in Fig.~\ref{fig:sr}, for each request, SPR \ding{182} extracts the final-layer hidden states $H_i$ from the shared
lightweight LLM prefill pass, \ding{183} projects them into a semantic vector $v_i$, \ding{184} evaluates candidate prefillers by jointly considering semantic affinity and load pressure, \ding{185} dispatches the request to the prefiller with the lowest routing score, and \ding{186} updates the selected prefiller's semantic centroid and load state through feedback.

\subsubsection{Semantic Vector Extraction}\label{subsec:fingerprint}
For request $i$ with prompt token sequence $x_i$, the lightweight LLM
produces the final-layer hidden states
$H_i\in\mathbb{R}^{p_i\times d}$, where $p_i$ is the prompt length and $d$
is the hidden dimension. SPR aggregates token-level representations through
mean pooling:

\begin{equation}
h_i=\frac{1}{p_i}\sum_{t=1}^{p_i}H_i[t,:]\in\mathbb{R}^{d}.
\label{eq:meanpool}
\end{equation}
Mean pooling captures the overall prompt semantics by incorporating
information from all prompt tokens. To reduce routing overhead and improve
the robustness of semantic distance estimation, SPR further projects $h_i$
into a low-dimensional semantic space using PCA. Given the offline-fitted projection matrix $U\in\mathbb{R}^{d'\times d}$ and mean vector $\bar{h}\in\mathbb{R}^{d}$, the semantic vector is computed as

\begin{equation}
v_i=U(h_i-\bar{h})\in\mathbb{R}^{d'},\qquad d'\ll d.
\label{eq:project}
\end{equation}
Only the low-dimensional semantic vector $v_i$ is retained for routing, and the
original hidden states are neither stored nor processed by SPR. The PCA parameters remain fixed during serving, and all requests and prefiller centroids are represented in the same projected semantic space.
Therefore, workload drift does not invalidate the routing metric, as SPR
relies only on relative distances between request vectors and online-updated
centroids within this shared space. If substantial distribution shifts occur,
the PCA projection can be refitted offline with negligible overhead; after
such an update, prefiller centroids are reinitialized in the new semantic
space through the same warm-up procedure.

\subsubsection{Semantic- and Load-Aware Prefill Routing}
\label{subsec:scoring}

For each healthy prefiller $P_m$, SPR maintains a compact routing state
consisting of a semantic centroid (SC) $c_m\in\mathbb{R}^{d'}$ and a recent
token-level load metric $L_m$, which records the prompt-token volume recently
dispatched to $P_m$. Given the semantic vector $v_i$ of an incoming request,
SPR jointly considers semantic affinity and load pressure for prefiller
selection.

The semantic affinity between request $R_i$ and prefiller $P_m$ is measured by
the distance between the request vector and the prefiller centroid:

\begin{equation}
D_m=\lVert v_i-c_m\rVert^2 .
\label{eq:distance}
\end{equation}
A smaller $D_m$ indicates that $P_m$ has recently served semantically related
requests, increasing the likelihood that requests with reusable prefix
patterns are colocated at the same prefiller. Note that semantic similarity
itself does not guarantee prefix-cache reuse; the actual prefix matching and KV
reuse are still performed by the underlying serving engine. SPR only uses
semantic proximity as a routing signal to improve the probability of cache
locality.

To avoid repeatedly routing requests to overloaded prefillers, SPR introduces
a normalized load penalty:

\begin{equation}
\Phi_m=\eta\frac{L_m}{\mu},
\label{eq:loadpenalty}
\end{equation}
where

\begin{equation}
\mu=\frac{1}{|\mathcal{P}|}\sum_{j\in\mathcal{P}}L_j
\end{equation}
is the average load among healthy prefillers $\mathcal{P}$, and $\eta\geq0$
controls the tradeoff between cache affinity and load balance. 

Final score combines semantic affinity and load pressure:

\begin{equation}
S_m=D_m+\Phi_m
=\lVert v_i-c_m\rVert^2+\eta\frac{L_m}{\mu},
\label{eq:score}
\end{equation}

and $R_i$ is dispatched to the prefiller with minimum score:

\begin{equation}
m^\star=\arg\min_{m\in\{1,\dots,M\}}S_m .
\label{eq:argmin}
\end{equation}

When a prefiller has not served any request, its semantic centroid is undefined. SPR therefore initializes unassigned prefillers through a warm-up phase by directing the first requests to them and constructing their centroids from the corresponding semantic vectors. 

\subsubsection{Feedback Loop and State Update}
\label{subsec:feedback}

After dispatching $R_i$ to $P_{m^\star}$, SPR updates the
routing state using information available at the gateway. The SC of the selected prefiller is updated by an exponential moving average (EMA):

\begin{equation}
C_{m^\star}\leftarrow
(1-\alpha)C_{m^\star}+\alpha v_i ,
\label{eq:ema}
\end{equation}

where $\alpha$ controls the adaptation rate. Compared with cumulative averaging, EMA enables each centroid to track recent semantic patterns instead of being dominated by stale history.

The load state $L_m$ is maintained using a sliding window over recently dispatched prompt-token volumes. This design avoids requiring backend-specific execution telemetry while providing a lightweight approximation of current prefill pressure. The resulting routing state consists of $(C_m,L_m)$ for each prefiller, together with at most $\Pi$ window records. Therefore, SPR requires only $O(Md'+\Pi)$ routing state, independent of the total number of processed requests, unlike prefix-index structures whose states grow with observed prefix diversity.

\subsection{Length-Aware Decode Router}
\label{subsec:decode-router}

\begin{figure}
    \centering
    \includegraphics[width=1\linewidth]{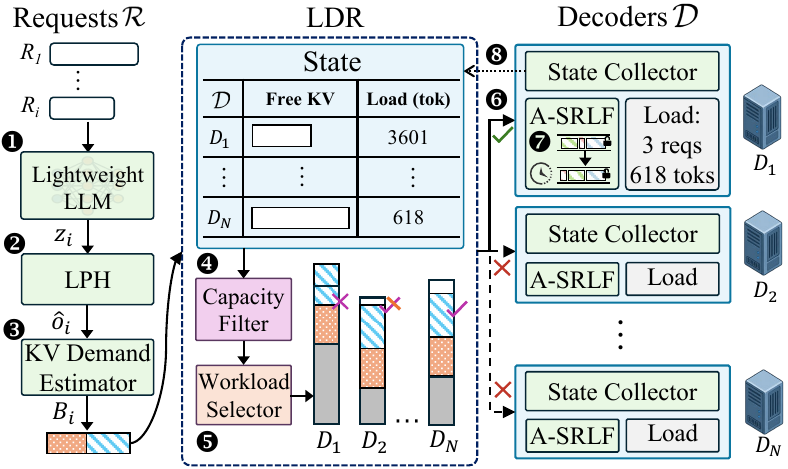}
    \caption{Architecture of the Length-Aware Decode Router (LDR).}
    \label{fig:lar}
    
\end{figure}

LDR places each request on a decoder that can accommodate its predicted KV cache demand while maintaining balanced utilization across decoders. As shown in Fig.~\ref{fig:lar}, for each request, LDR 
\ding{182} extracts the last-token hidden state $z_i$ from the shared
lightweight LLM prefill pass, \ding{183} predicts the output length $\hat{o}_i$ through a length prediction head (LPH), and \ding{184} converts the prediction into the estimated KV cache footprint $B_i$. It then \ding{185} filters out decoders with insufficient free KV capacity and \ding{186} selects the decoder with the smallest workload, before \ding{187} dispatching the request. Within each decoder, \ding{188} requests are scheduled by Aged Shortest-Remaining-Length First (A-SRLF), while \ding{189} a state collector continuously updates decoder capacity and
workload information.

\subsubsection{Output Length Prediction}
\label{subsec:length-pred}
LDR predicts each request's output length before decode dispatching to
enable length-aware decode routing. The estimation is derived from the shared lightweight LLM prefill pass introduced in \S\ref{sec:semantic-routing}, allowing LDR to obtain the required routing signals without additional model invocation. Unlike SPR, which exploits mean-pooled representations for prompt semantics, length prediction leverages the hidden state of the last prompt
token:

\begin{equation}
  z_i = H_i[p_i,:] \in \mathbb{R}^{d}.
  \label{eq:lasttoken}
\end{equation}

The last-token representation is  aligned with autoregressive generation, as decoding starts from this state and therefore
captures information correlated with future token generation. We attach a
lightweight LPH to map $z_i$ to the expected output length. Since output lengths typically exhibit a heavy-tailed distribution, LPH is trained to regress in logarithmic space:
\begin{equation}
  \hat{o}_i = \exp\!\bigl(\mathrm{LPH}(z_i)\bigr)-1,
  \label{eq:lph}
\end{equation}
where LPH is implemented as a two-layer MLP trained with target
$\log(1+o_i)$ and $o_i$ denotes the observed output length.

We train LPH using 15K prompts collected from ToolBench G1 (10K) and
ShareGPT (5K). Specifically, responses are generated
using two representative teacher models, Llama-3.1-8B and Qwen3-14B, under
diverse decoding configurations with temperatures
$\{0.0,0.3,0.5,0.7\}$. For each prompt, the maximum observed output length
across models and configurations is used as the supervision target, providing
a conservative estimation of its potential KV cache demand.

This design follows the asymmetric impact of prediction errors in decode
scheduling. Underestimating output length may cause insufficient KV cache
capacity, queue buildup, or request preemption, whereas overestimation mainly
reduces packing efficiency and can be mitigated by paged KV cache management
and dynamic memory allocation. The LPH introduces negligible overhead as it
only adds a lightweight MLP on top of the shared hidden representation.

\begin{algorithm}[t]
\caption{Length-Aware Decode Routing and Scheduling}
\label{alg:ladr}
\begin{algorithmic}[1]
\Require Request $R_i$ with prompt length $p_i$ and predicted output length
$\hat{o}_i$; decoder states
$\{(C_n^D,\widehat{W}_n^D,\mathcal{Q}_n^D)\}_{n=1}^{N}$;
aging factor $\beta$; protection threshold $\gamma$

\Statex \textbf{\textit{Inter-decoder placement}}
\State $\hat{B}_i \gets p_i+\hat{o}_i$
\State $\mathcal{F}\gets\{n:\hat{B}_i\le C_n^D\}$

\If{$\mathcal{F}\neq\emptyset$}
    \State $a\gets\arg\min_{n\in\mathcal{F}}\widehat{W}_n^D$
\Else
    \State $a\gets\arg\max_n C_n^D$
\EndIf

\State Dispatch $R_i$ to decoder $D_a$
\State $\mathcal{Q}_a^D\gets\mathcal{Q}_a^D\cup\{R_i\}$
\State Update $C_a^D$ and $\widehat{W}_a^D$

\Statex \textbf{\textit{Intra-decoder scheduling}}
\ForAll{$R_j\in\mathcal{Q}_a^D$}
    \State $\hat{o}^{\mathrm{rem}}_j
        \gets \max\{0,\hat{o}_j-g_j\}$
    \State $r_j\gets
        \hat{o}^{\mathrm{rem}}_j-\beta w_j$
\EndFor
\State Protect active $R_j$ if
$g_j/\max\{1,\hat{o}_j\}\ge\gamma$
\State Retain protected requests; schedule others by increasing $r_j$
\end{algorithmic}
\end{algorithm}

\subsubsection{Inter-Decoder Placement}\label{subsec:decode-select}
Since decoding is memory-bound, LDR performs admission based on the
estimated KV cache demand of each request. The routing procedure is summarized in Algorithm~\ref{alg:ladr}\footnote{For simplicity, Algorithm~\ref{alg:ladr} omits the time index.}. A request requires KV cache space for both prompt tokens and generated tokens. Therefore, its required capacity is estimated as
\begin{equation}
\hat{B}_i=p_i+\hat{o}_i,
\label{eq:kv_demand}
\end{equation}
where capacity is measured in KV cache tokens, consistent with modern token-based KV cache management.

Each decoder $D_n$ maintains its available KV capacity
$C_n^D(t)$. For workload estimation, LDR uses the predicted remaining
generation demand:
\begin{equation}
\hat{W}_n^D(t)
=
\sum_{R_j\in\mathcal{Q}_n^D(t)}
\hat{o}_j^{\mathrm{rem}}(t),
\end{equation}
where $\hat{o}_j^{\mathrm{rem}}$ denotes the predicted remaining output
tokens of $R_j$. For a new request, LDR first identifies feasible decoders $\mathcal{F}=\{n:B_i\le C_n^{D}(t)\}.$ This capacity-aware filtering prevents requests from exceeding decoder memory and avoids costly preemption. Among feasible decoders, LDR selects the one with the smallest workload $a_i^{D}=\arg\min_{n\in\mathcal{F}}\hat{W}_n^{D}(t)$, which balances decode workload by avoiding already congested decoders. If no decoder is immediately feasible, LDR selects the decoder with the largest available capacity. 

The required routing state is lightweight and updated online. A state collector
periodically reports decoder capacity and workload, enabling LDR to maintain an
up-to-date view of cluster conditions.



\subsubsection{Intra-Decoder Scheduling}
\label{sec:asrlf}
While inter-decoder scheduling balances load \emph{across} decode
instances, queueing \emph{within} an instance still affects tail latency: a long
request can block many short ones behind it, causing HOL blocking~\cite{shahout2025trail}. Some works~\cite{fu2024ltr} adopt SJF-like scheduling to mitigate this, but SJF faces two problems: (i) long requests may starve, and, more importantly, (ii) a running long request may be preempted, wasting its already-computed KV cache. 

To address both, we extend SJF into A-SRLF. Each queued request is ranked by
\begin{equation}
  r_i(t) = \max\!\bigl(0,\ \hat{o}_i - g_i(t)\bigr) - \beta\, w_i(t),
\end{equation}
where $g_i(t)$ is the number of tokens already generated, $w_i(t)$ the waiting
time, and $\beta$ is the aging rate measured in tokens per second; the request with the \emph{smallest} rank is served first. Thus fresh short jobs are served first, while aging ensures that a waiting request outranks any newer arrival after at most
$(\hat{o}_i - g_i(t))/\beta$ time, a tunable starvation
bound~\cite{DBLP:journals/pomacs/ScullyHS18}.

Preemption is likewise driven by the prediction. When memory must be reclaimed,
the victim is the running request with the largest predicted remaining length
$\hat{o}_i - g_i(t)$, chosen only among requests that have completed less than a
fraction $\gamma$ of their prediction; near-complete requests are
non-evictable, as recomputing them wastes the most work. Each request is
preempted at most $K$ times to guarantee eventual service. Together these rules
bound waiting time, per-request recomputation, and post-eviction delay.

\section{Experiments}\label{sec:eval}
\subsection{Experimental Setup}
We evaluate Prism on a single server equipped with $8\times$ NVIDIA A100-SXM4-80GB GPUs.
Prism is built on SGLang (v0.5.15.post1), with the Prism gateway implemented in Rust on top of sgl-model-gateway (v0.3.2). Cross-GPU KV cache transfer is enabled through RDMA using the Mooncake transfer engine (v0.3.11.post1), and Redis (v7.0.15) maintains runtime routing states. Runtime worker states are collected every 500\,ms. We deploy a PD-disaggregated architecture with four GPUs serving as prefillers and four as decoders. To evaluate heterogeneous resource scenarios, we configure decoder instances with a 4:2:2:1 KV cache capacity ratio. Requests are generated following a Poisson arrival process, where the request rate is varied to evaluate system performance under different workload intensities. For Prism, SPR uses $\eta=0.01$ for the load penalty, a
sliding-window size of $S=1000$ requests, a semantic vector dimension of 32, and an EMA smoothing factor $\alpha=0.05$ for centroid updates. LDR uses an aging factor $\beta=5$, a protection fraction $\gamma=0.7$, and a maximum of $K=4$ preemptions.

\begin{table}[t]
\centering
\setlength{\tabcolsep}{2pt}
\caption{Workload characteristics. Lengths are reported as
(minimum, maximum) numbers of tokens.}
\label{tab:workload}
\begin{tabular}{c|ccc}
\toprule
workload & Request & Prompt Length& Output Length\\
\midrule
ToolBench & 302,394 & (335, 1,674) & (10, 680)\\
APPS & 1,000 & (49, 1,271) & (9, 1,294)\\
\bottomrule
\end{tabular}

\end{table}

\textbf{Models and Baselines.}
We evaluate Prism on two LLMs, Llama-3.1-8B and Qwen3-14B. For prefill
routing, we compare against vLLM Production Stack
(v0.1.11)~\cite{vllmprodstack}, sgl-model-gateway
(v0.3.2)~\cite{zheng2024sglang}, and Preble-PD. Preble-PD is our adaptation
of Preble to PD-disaggregated serving, implemented using the same deployment and configuration as the vLLM baseline. For output-length prediction, we compare against MAPS~\cite{zhang2026maps}, PO-IT~\cite{zheng2023rlp}, and $S^3$~\cite{jin2023s3}. For E2E evaluation,
we compare Prism with Preble-PD, vLLM (v0.25.1), and SGLang (v0.5.15.post1), using their corresponding routing implementations. All
systems are evaluated under the same PD-disaggregated deployment, hardware,
and workload settings.

\textbf{Workloads. }Unlike general chat workloads such as ShareGPT~\cite{sharegpt}, which typically contain limited shared contexts, we evaluate two workloads with recurring prefixes and diverse generation patterns: tool-use agents and code generation. For tool use, we adopt the G1 split of ToolBench~\cite{qin2024toolllm}, where each request combines retrieved tool documentation in the system prompt with a user instruction. Requests invoking the same tool therefore share prefixes while retaining diverse query
semantics. For code generation, we use APPS~\cite{hendrycks2021measuring} and,
following prior work~\cite{srivatsa2025preble,juravsky2024hydragen}, prepend shared code demonstrations to each problem. The common prefix enables reuse, whereas the problem descriptions produce diverse semantics and output lengths. Table~\ref{tab:workload} summarizes the workload characteristics.

\textbf{Metrics. }
Prefix cache hit rate measures token-level KV reuse: $\sum_i c_i/\sum_i p_i$, where $c_i$ and $p_i$ denote the cached and total prompt tokens of request $R_i$, respectively, as reported by the serving engine. Load skew captures persistent imbalance across prefill workers and is defined as $\max_m A_m/(\frac{1}{M}\sum_m A_m)$, where $A_m$ is the cumulative prompt-token volume dispatched to prefiller $P_m$ during the evaluation period. We report TTFT, TPOT, and E2E latency (median
and P99). We further report goodput~\cite{zhong2024distserve}, defined as the number of completed requests per second satisfying both latency SLOs, with
TTFT $\leq 2000$\,ms and TPOT $\leq 100$\,ms.



\subsection{Prefill Routing: Reuse, Balance, and Scalability}

We evaluate SPR on the ToolBench, which exhibits realistic and skewed prefix reuse patterns from shared tool descriptions. We evaluate prefill routing from three perspectives: cache reuse,
load balance, and routing overhead.

\begin{figure}[tbp]
  \centering
  \includegraphics[width=\linewidth]{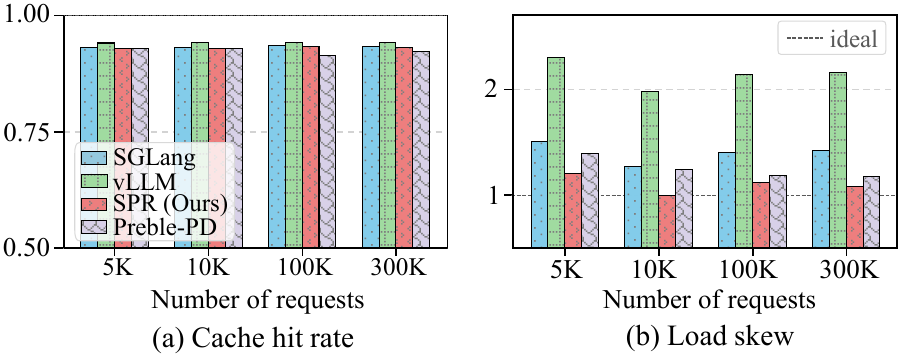}
  \caption{Prefill routing performance on ToolBench as the request count scales from 5K to 300K.}
  \label{fig:prefill-main}
  
\end{figure}

\textbf{Cache reuse and load balance.}
SPR aims to preserve cache locality while avoiding the load concentration
caused by cache affinity. Under a fixed request rate of 20\,req/s, we scale the
trace from 5K to 300K requests. SPR maintains cache hit rates comparable to the
prefix-based baselines while achieving consistently better load balance. As shown in
Fig.~\ref{fig:prefill-main}(a), SPR remains within 0.21 percentage points of
SGLang and 1.31 percentage points of vLLM across all scales. It also matches
Preble-PD at 5K and 10K requests and outperforms it at larger scales,
demonstrating that semantic proximity can effectively preserve cache locality
without explicit prefix-level routing state. Meanwhile, Fig.~\ref{fig:prefill-main}(b) shows that SPR consistently achieves the lowest load skew, ranging from 1.024 to 1.239 and remaining close to the
ideal value of 1.0. Compared with SGLang, vLLM, and Preble-PD, SPR reduces load
skew by up to 24.2\%, 50.5\%, and 19.6\%, respectively. vLLM exhibits the
highest skew because its prefix-aware routing lacks explicit load control,
whereas SGLang and Preble-PD incorporate load considerations but still produce
greater imbalance than SPR. By jointly considering semantic affinity and
token-level load, SPR prevents persistent hotspots without sacrificing cache
hit rate.

\begin{figure}[t]
  \centering
  \includegraphics[width=\linewidth]{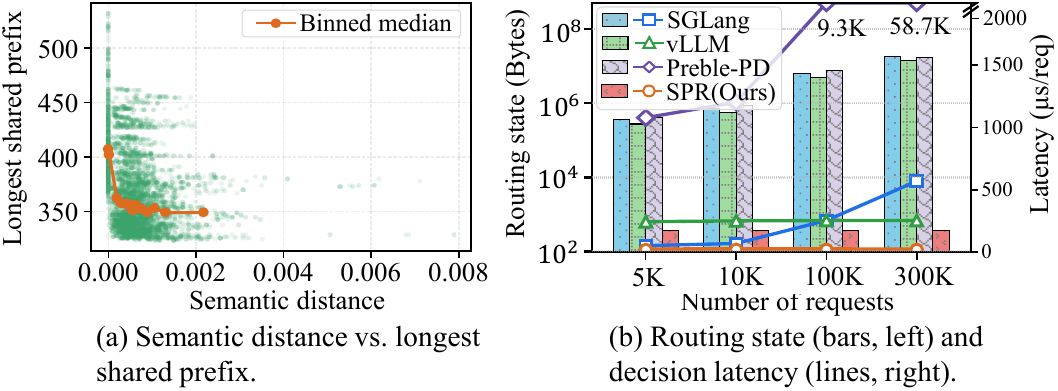}
  \caption{Semantic locality and routing overhead on ToolBench.}
  \label{fig:semantic-exp}
  
\end{figure}

\textbf{Semantic locality and routing overhead.}
A key question behind SPR is whether semantic similarity can serve as an effective routing signal for prefix reuse. Fig.~\ref{fig:semantic-exp}(a) shows the relationship between semantic distance and shared-prefix length on ToolBench. Requests with smaller semantic distances tend to share longer prefixes, indicating that semantic proximity provides a useful proxy for prefix locality, although the final KV cache matching is still performed by the serving engine.

Beyond improving cache locality, SPR also reduces routing overhead by
maintaining a compact fixed-size semantic state instead of prefix-dependent
routing metadata. As shown in Fig.~\ref{fig:semantic-exp}(b), its routing state
remains only 4.5\,KB as the workload scales from 5K to 300K requests, whereas
SGLang, vLLM, and Preble-PD increase to 18.3\,MB, 14.6\,MB, and 17.6\,MB,
respectively. SPR also maintains nearly constant routing latency around
22\,$\mu$s, while SGLang increases to 569.9\,$\mu$s and Preble-PD incurs
substantial overhead as the workload grows.

\begin{figure}[t]
  \centering
  \includegraphics[width=0.95\linewidth]{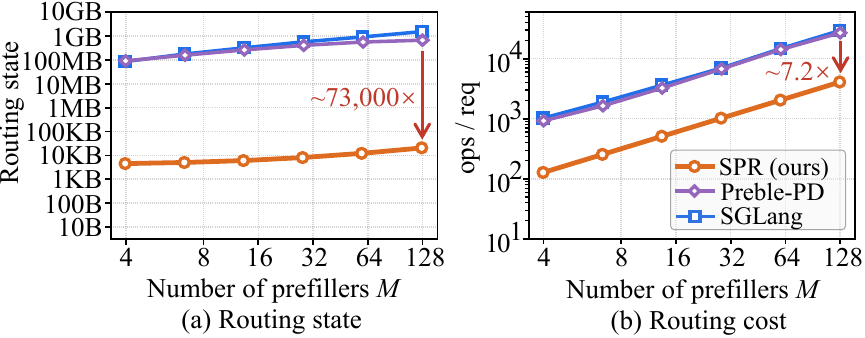}
  \caption{Scalability analysis as the $\mathcal{P}$ scales from $M=4$ to 128 workers.}
  \label{fig:scaleout}
  
\end{figure}

\textbf{Scalability Analysis. }
To evaluate routing scalability beyond our physical testbed, we use a trace-driven simulator that replays the ToolBench workload and scales the number of prefillers $M$ from 4 to 128, with 4,000 requests assigned to each prefiller. We measure routing-state size and per-request decision cost, and compare SPR with SGLang and Preble-PD. We omit vLLM because its hash-based routing cost cannot be accurately modeled without reproducing the underlying hash table implementation. Fig.~\ref{fig:scaleout} shows that prefix-aware approaches incur rapidly increasing overhead as the cluster scales. At $M=128$, SGLang and Preble-PD require approximately 1.5\,GB and 622\,MB of routing state, respectively, while SPR maintains one SC per worker and a fixed load window, requiring only 20\,KB. Similarly, SPR performs fixed-dimensional distance evaluations and reduces routing cost by up to $7.2\times$. These results demonstrate that decoupling routing state from prefix diversity enables scalable prefill routing.

\begin{table}[htbp]
  \centering
  \caption{Output length prediction quality}
    \begin{tabular}{c|cccc}
    \hline
    Workload & Method & MAE ↓ & Acc-50 ↑ & Acc-100 ↑ \\
    \midrule
    \multirow{4}[2]{*}{ToolBench} & \textbf{LPH}   & \textbf{105} & \textbf{65.7\%} & \textbf{74.5\%} \\
          & MAPS  & 217   & 52.6\%  & 61.7\% \\
          & PO-IT  & 321   & 42.6\%  & 55.6\% \\
          & $S^3$    & 182   & 63.4\%    & 69.2\% \\
    \midrule
    \multirow{4}[2]{*}{APPS} & \textbf{LPH}   & \textbf{62} & \textbf{58.6\%} & \textbf{82.3\%} \\
          & MAPS  & 90    & 48.3\%  & 76.2\% \\
          & PO-IT  & 104   & 46.9\%  & 64.1\% \\
          & $S^3$    & 99    & 32.0\%    & 64.8\% \\
    \hline
    \end{tabular}%
  \label{tab:prediction_accuracy}%
  
\end{table}%

\begin{figure*}[!t]
    \centering
    \includegraphics[width=\linewidth]{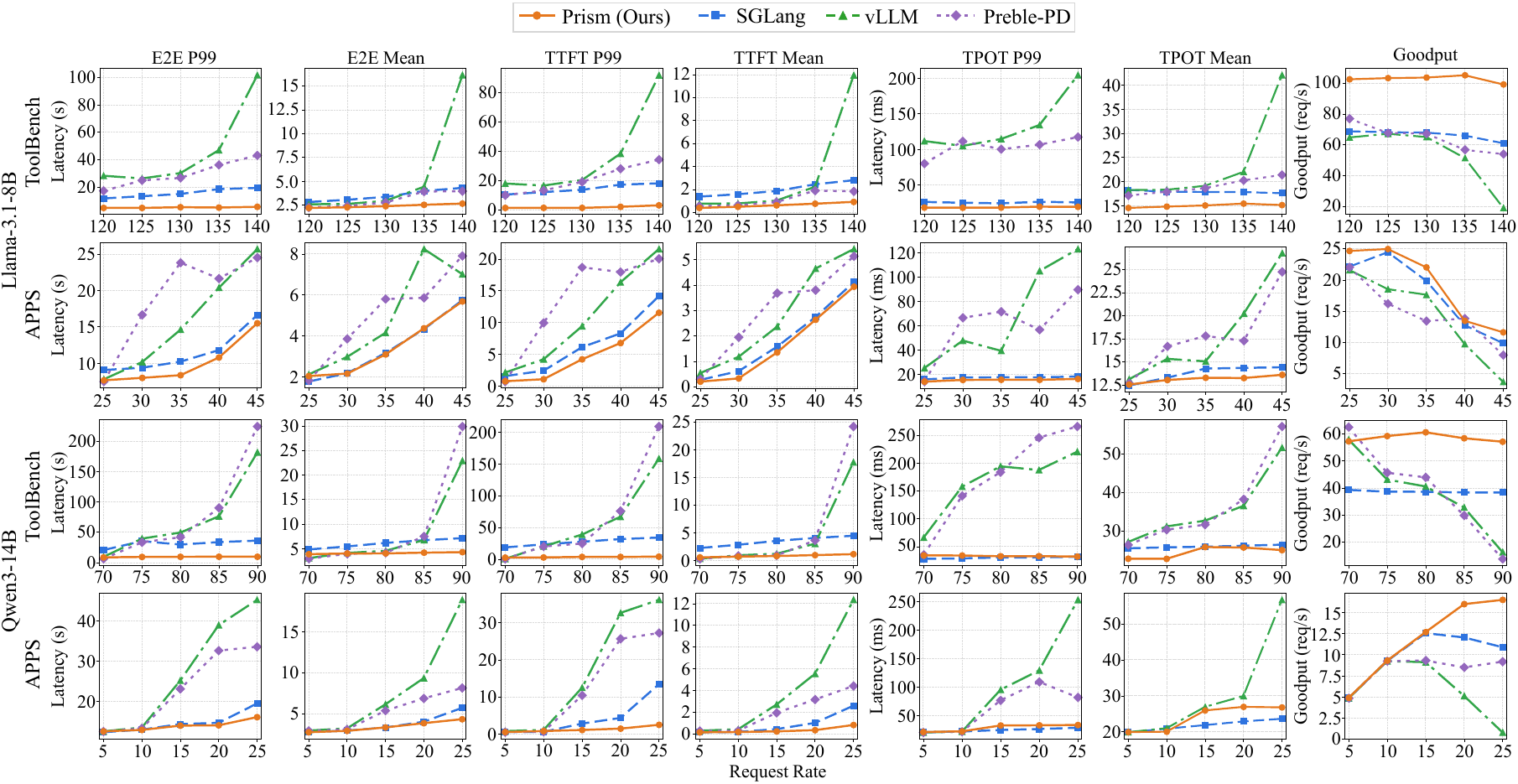}
    \caption{Scheduling performance on Llama-3.1-8B and Qwen3-14B under different workloads.}
    \label{fig:main}
    
\end{figure*}

\subsection{Length Prediction: Accuracy}
Accurate output length estimation is essential for LDR, as decoder placement must anticipate each request's future generation demand before execution begins. We compare LPH with representative output-length predictors in
Table~\ref{tab:prediction_accuracy}. We use MAE, Acc-50, and Acc-100 to characterize prediction error and practical scheduling reliability. MAE measures the average deviation between predicted and actual output lengths, while Acc-50 and Acc-100 denote the percentage of
requests whose prediction errors are within 50 and 100 tokens, respectively.

LPH consistently achieves the best prediction performance across both workloads. On ToolBench, LPH reduces MAE to 105 tokens, compared with 182, 217, and 321 tokens for $S^3$, MAPS, and PO-IT, respectively. It also achieves the highest Acc-100 of 74.5\%, improving
over $S^3$ and PO-IT by 5.3 and 18.9 percentage points. Similar improvements are
observed on APPS, where LPH achieves the lowest MAE and highest accuracy among
all baselines. These results demonstrate that LPH provides reliable
output-length estimation for downstream scheduling.

\subsection{End-to-End Serving Performance}

\textbf{E2E Latency.}
To expose system behavior near saturation rather than only under light load, we sweep the Poisson arrival rate until one or more systems approach overload for each model--workload pair. As shown in Fig.~\ref{fig:main}, Prism remains
competitive at low rates and degrades much more gracefully as the load increases. At the highest ToolBench rates, Prism reduces E2E P99 latency over SGLang, vLLM, and Preble-PD by 70.5\%, 94.3\%, and 86.7\%, respectively, on Llama-3.1-8B, and by 73.5\%, 94.7\%, and 95.7\% on Qwen3-14B. Across the four high-rate endpoints, the corresponding E2E mean reductions reach 39.8\%, 83.4\%, and 85.6\%, respectively. Similar benefits appear on APPS, where Prism reduces high-load E2E P99 latency by up to 17.3\% over SGLang, 64.3\% over
vLLM, and 51.9\% over Preble-PD. Although Preble-PD can be competitive at low rates, its latency rises sharply near saturation, particularly on Qwen3-14B
ToolBench. These results show that coordinated prefill and decode scheduling allows Prism to sustain stable latency under increasing load.

\textbf{TTFT and TPOT.}
We next decompose the E2E gains into TTFT and TPOT. Prism substantially reduces TTFT under high load by preserving cache affinity
while mitigating prefiller load skew. On Qwen3-14B ToolBench at 90\,req/s, Prism lowers TTFT P99 by 88.0\%, 97.4\%, and 98.0\% relative to SGLang, vLLM, and Preble-PD, respectively. Meanwhile, Prism maintains stable TPOT by matching predicted generation demand with decoder memory and workload states. On the same workload, its TPOT P99 is within 1.2\% of SGLang while remaining 85.4\% and
87.9\% lower than vLLM and Preble-PD. On Qwen3-14B APPS at 25\,req/s, Prism reduces TTFT P99 by 81.7\%, 93.2\%, and 91.0\% over the three baselines. Although its TPOT P99 is 16.4\% higher than SGLang, it remains
86.5\% and 58.6\% lower than vLLM and Preble-PD, yielding a lower overall E2E latency. These results indicate that Prism alleviates prefill load skew while preventing severe decode degradation under overload.

\textbf{Goodput.}
At low arrival rates, all systems achieve similar goodput because the offered load remains within their serving capacity. The differences become pronounced near saturation, where queue buildup and latency violations cause baseline
goodput to collapse. On Llama-3.1-8B ToolBench at 140\,req/s, Prism achieves 1.62$\times$, 5.18$\times$, and 1.84$\times$ the goodput of SGLang, vLLM, and Preble-PD, respectively. On Qwen3-14B APPS at 25\,req/s, these improvements
reach 1.52$\times$, 21.2$\times$, and 1.80$\times$. Prism therefore not only
reduces request latency but also sustains substantially higher SLO-compliant
serving capacity under overload.

\subsection{Ablation and Sensitivity Study}

\begin{figure}[t]
  \centering
  \includegraphics[width=\linewidth]{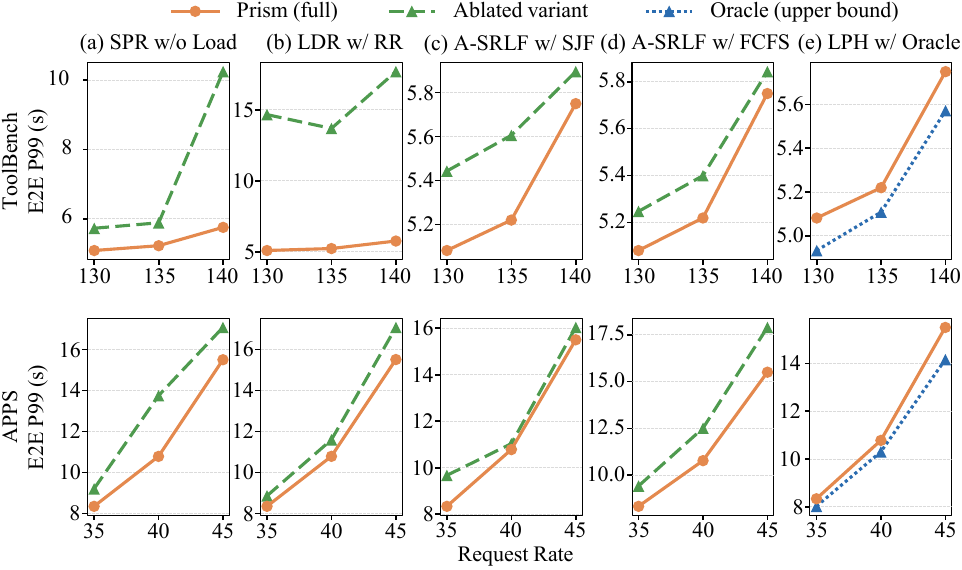}
  \caption{Ablation study of Prism components on Llama-3.1-8B.}
  \label{fig:ablation}
  
\end{figure}

\textbf{Ablation Study. } We conduct controlled ablations to quantify the contribution of each Prism component. Each variant replaces only one component while keeping the remaining modules unchanged. Specifically, we remove the load penalty from SPR (SPR w/o Load), replace the length-aware inter-decoder router with RR dispatch (LDR w/ RR), replace the intra-decoder scheduler with SJF and FCFS (A-SRLF w/ SJF and A-SRLF w/ FCFS), and replace predicted lengths with ground-truth lengths (LPH w/ Oracle) to estimate the upper bound of perfect length prediction. As shown in Fig.~\ref{fig:ablation}, removing any individual component leads to
higher E2E P99 latency, demonstrating that each design contributes to the
overall performance. Removing the load penalty from SPR significantly increases latency under high request rates, as semantic-only routing tends to concentrate requests on cache-similar prefillers and creates load hotspots. LDR w/ RR causes the largest degradation, especially on ToolBench, where E2E P99 increases from 5.7\,s to nearly 18\,s at 140\,req/s. This confirms that decoder placement must consider future generation demand rather than only distributing requests evenly.

The intra-decoder scheduling ablations further show the benefit of A-SRLF. Compared with SJF and FCFS, A-SRLF achieves lower tail latency by balancing short-request preference with ageing and progress protection, avoiding both
HOL blocking and starvation. Finally, replacing LPH with oracle lengths provides only limited improvement, with the performance gap remaining small across workloads. This indicates that LPH already provides sufficiently accurate length estimates for effective routing.

\begin{figure}[ht]
  \centering
  \includegraphics[width=\linewidth]{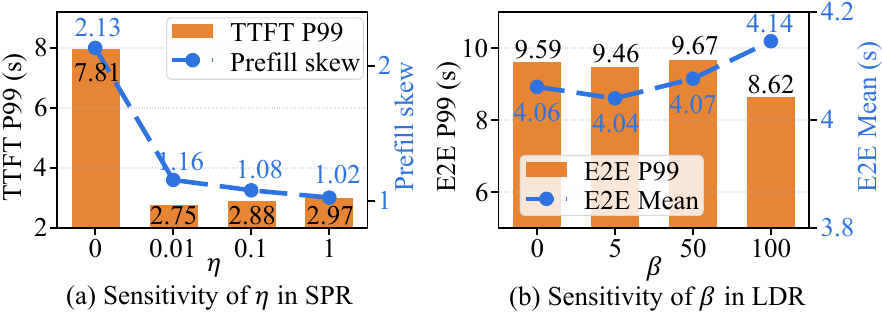}
  \caption{Sensitivity analysis on ToolBench with Qwen3-14B.}
  \label{fig:sensitivity}
  
\end{figure}

\textbf{Parameter Sensitivity. }
We investigate the impact of two key parameters in Prism, including the load penalty $\eta$ in SPR and the aging factor $\beta$ in LDR. As shown in Fig.~\ref{fig:sensitivity}(a), increasing $\eta$ encourages load-aware routing and effectively reduces prefill skew. When $\eta$ increases from 0 to 1, the prefill skew decreases from 2.13 to 1.02, reducing TTFT P99 from 7.81\,s to 2.97\,s. Meanwhile, aggressively increasing the load weight may sacrifice prefix reuse, introducing an inherent trade-off between cache affinity and workload distribution. Fig.~\ref{fig:sensitivity}(b) shows that increasing $\beta$ strengthens the aging effect and improves the priority of long-waiting requests. With $\beta=100$, Prism achieves the lowest E2E P99 latency of 8.62\,s, while the mean E2E latency slightly increases due to the reduced preference for short requests. These results demonstrate that Prism provides effective control over routing and scheduling trade-offs by tuning \(\eta\) and \(\beta\).

\begin{figure}[ht]
  \centering
  \includegraphics[width=\linewidth]{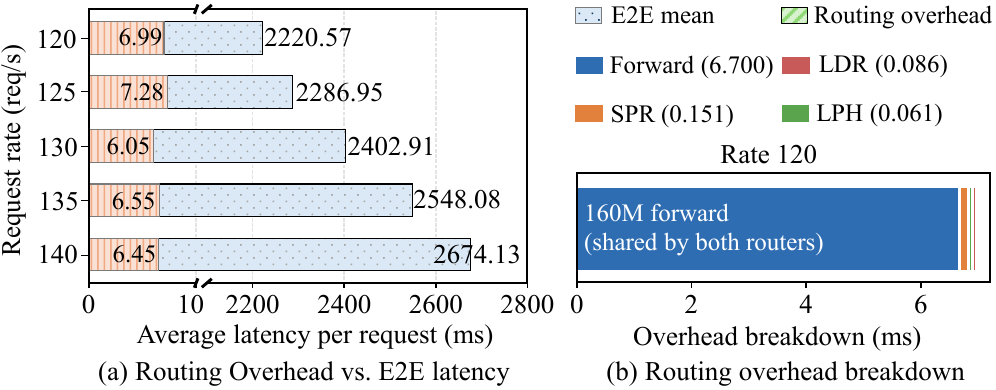}
  \caption{Runtime overhead analysis on ToolBench with Llama-3.1-8B.}
  \label{fig:overhead}
  
\end{figure}

\subsection{Overhead Analysis}\label{sec:overhead}
Prism uses a single prefill-only forward pass to derive semantic and output-length signals. We evaluate its runtime overhead on ToolBench using
Llama-3.1-8B, measuring the additional latency of the shared lightweight LLM
forward pass and subsequent routing operations under different request rates. Fig.~\ref{fig:overhead}(a) shows that the total overhead remains nearly stable at around 7\,ms as the request rate increases from 120 to 140\,req/s. Compared with the average E2E latency, the introduced overhead accounts for approximately 0.3\%. Fig.~\ref{fig:overhead}(b) further breaks down this cost: the shared 160M-model forward pass contributes 6.7\,ms, while SPR, LPH, and LDR incur only 0.151\,ms, 0.061\,ms, and 0.086\,ms, respectively. These results demonstrate that Prism provides coordinated prefill-decode routing with negligible runtime overhead.

\section{Conclusion}
We presented \textbf{Prism}, a unified routing framework for
PD-disaggregated LLM serving. Prism derives semantic and output-length signals
from a single lightweight prefill-only ingress pass. Its semantic-aware prefill
router balances cache affinity and load with compact, request-independent
routing state, while its length-aware decode router enables demand-aware
placement and aging-aware intra-decoder scheduling to mitigate decode
congestion. Experiments across two LLMs, two workloads, and three routing
baselines show that Prism maintains effective KV-cache reuse with substantially
lower routing overhead and reduces E2E P99 latency by up to 95.7\% compared with
existing prefix-aware approaches. These results demonstrate Prism's
practicality for scalable cluster-level LLM serving.

\clearpage
\bibliography{reference}

@inproceedings{yu2022orca,
  author    = {Gyeong-In Yu and Joo Seong Jeong and Geon-Woo Kim and Soojeong Kim and Byung-Gon Chun},
  title     = {{Orca}: A Distributed Serving System for Transformer-Based Generative Models},
  booktitle = {OSDI},
  pages     = {521--538},
  year      = {2022}
}

@inproceedings{kwon2023vllm,
  author    = {Woosuk Kwon and Zhuohan Li and Siyuan Zhuang and Ying Sheng and Lianmin Zheng and Cody Hao Yu and Joseph E. Gonzalez and Hao Zhang and Ion Stoica},
  title     = {Efficient Memory Management for Large Language Model Serving with {PagedAttention}},
  booktitle = {SOSP},
  pages     = {611--626},
  year      = {2023}
}

@inproceedings{li2023alpaserve,
  author    = {Zhuohan Li and Lianmin Zheng and Ying Sheng and Beidi Chen and Cody Hao Yu and Yida Wang and Joseph E. Gonzalez and Ion Stoica},
  title     = {{AlpaServe}: Statistical Multiplexing with Model Parallelism for Deep Learning Serving},
  booktitle = {OSDI},
  pages     = {663--679},
  year      = {2023}
}

@inproceedings{miao2024spotserve,
  author    = {Xupeng Miao and Chunan Shi and Jiangfei Duan and Xiaoli Xi and Dahua Lin and Bin Cui and Zhihao Jia},
  title     = {{SpotServe}: Serving Generative Large Language Models on Preemptible Instances},
  booktitle = {ASPLOS},
  pages     = {1112--1127},
  year      = {2024}
}

@inproceedings{zhong2024distserve,
  author    = {Yinmin Zhong and Shengyu Liu and Junda Chen and Jianbo Hu and Yibo Zhu and Xuanzhe Liu and Xin Jin and Hao Zhang},
  title     = {{DistServe}: Disaggregating Prefill and Decoding for Goodput-Optimized Large Language Model Serving},
  booktitle = {OSDI},
  pages     = {193--210},
  year      = {2024}
}

@inproceedings{patel2024splitwise,
  author    = {Pratyush Patel and Esha Choukse and Chaojie Zhang and {\'I}{\~n}igo Goiri and Aashaka Shah and Saeed Maleki and Ricardo Bianchini},
  title     = {{Splitwise}: Efficient Generative {LLM} Inference Using Phase Splitting},
  booktitle = {ISCA},
  year      = {2024}
}

@article{deepspeedmii,
  author  = {Connor Holmes and Masahiro Tanaka and Michael Wyatt and Ammar Ahmad Awan and Jeff Rasley and Samyam Rajbhandari and Reza Yazdani Aminabadi and Heyang Qin and Arash Bakhtiari and Lev Kurilenko and Yuxiong He},
  title   = {{DeepSpeed-FastGen}: High-Throughput Text Generation for {LLMs} via {MII} and {DeepSpeed-Inference}},
  journal = {arXiv preprint arXiv:2401.08671},
  year    = {2024}
}

@article{wu2024fastserve,
  author  = {Bingyang Wu and Yinmin Zhong and Zili Zhang and Gang Huang and Xuanzhe Liu and Xin Jin},
  title   = {Fast Distributed Inference Serving for Large Language Models},
  journal = {arXiv preprint arXiv:2305.05920},
  year    = {2023}
}

@inproceedings{sun2024llumnix,
  author    = {Biao Sun and Ziming Huang and Hanyu Zhao and Wencong Xiao and Xinyi Zhang and Yong Li and Wei Lin},
  title     = {{Llumnix}: Dynamic Scheduling for Large Language Model Serving},
  booktitle = {OSDI},
  pages     = {173--191},
  year      = {2024}
}

@inproceedings{zheng2024sglang,
  author    = {Lianmin Zheng and Liangsheng Yin and Zhiqiang Xie and Chuyue Sun and Jeff Huang and Cody Hao Yu and Shiyi Cao and Christos Kozyrakis and Ion Stoica and Joseph E. Gonzalez and Clark W. Barrett and Ying Sheng},
  title     = {{SGLang}: Efficient Execution of Structured Language Model Programs},
  booktitle = {NeurIPS},
  year      = {2024}
}

@inproceedings{srivatsa2025preble,
  author    = {Vikranth Srivatsa and Zijian He and Reyna Abhyankar and Dongming Li and Yiying Zhang},
  title     = {{Preble}: Efficient Distributed Prompt Scheduling for {LLM} Serving},
  booktitle = {ICLR},
  year      = {2025}
}

@misc{vllmprodstack,
  author       = {{vLLM Project}},
  title        = {{vLLM} Production Stack},
  howpublished = {\url{https://github.com/vllm-project/production-stack}},
  year         = {2025}
}

@article{hu2024inference,
  author  = {Cunchen Hu and Heyang Huang and Liangliang Xu and Xusheng Chen and Jiang Xu and Shuang Chen and Hao Feng and Chenxi Wang and Sa Wang and Yungang Bao and Ninghui Sun and Yizhou Shan},
  title   = {Inference without Interference: Disaggregate {LLM} Inference for Mixed Downstream Workloads},
  journal = {arXiv preprint arXiv:2401.11181},
  year    = {2024}
}

@article{arrow2025,
  author  = {Yu Wu and Tongxuan Liu and Yuting Zeng and Siyu Wu and Jun Xiong and Xianzhe Dong and Hailong Yang and Ke Zhang and Jing Li},
  title   = {{Arrow}: Adaptive Scheduling Mechanisms for Disaggregated {LLM} Inference Architecture},
  journal = {arXiv preprint arXiv:2505.11916},
  year    = {2025}
}

@article{tokenlake2025,
  author  = {Bingyang Wu and Zili Zhang and Yinmin Zhong and Guanzhe Huang and Yibo Zhu and Xuanzhe Liu and Xin Jin},
  title   = {{TokenLake}: A Unified Segment-Level Prefix Cache Pool for Fine-Grained Elastic Long-Context {LLM} Serving},
  journal = {arXiv preprint arXiv:2508.17219},
  year    = {2025}
}

@inproceedings{qin2025mooncake,
  author    = {Ruoyu Qin and Zheming Li and Weiran He and Jialei Cui and Feng Ren and Mingxing Zhang and Yongwei Wu and Weimin Zheng and Xinran Xu},
  title     = {{Mooncake}: Trading More Storage for Less Computation---A {KVCache}-Centric Architecture for Serving {LLM} Chatbot},
  booktitle = {FAST},
  pages     = {155--170},
  year      = {2025}
}

@inproceedings{bros,
  author    = {Borui Wan and Juntao Zhao and Chenyu Jiang and Chuanxiong Guo and Chuan Wu},
  title     = {{BROS}: Efficient {LLM} Serving on Hybrid Real-Time and Best-Effort Requests},
  booktitle = {INFOCOM},
  pages     = {1--10},
  year      = {2026}
}

@inproceedings{liu2025mell,
  author    = {Qianli Liu and Zicong Hong and Peng Li and Fahao Chen and Song Guo},
  title     = {{Mell}: Memory-Efficient Large Language Model Serving via Multi-{GPU} {KV} Cache Management},
  booktitle = {INFOCOM},
  pages     = {1--10},
  year      = {2025}
}

@inproceedings{jin2023s3,
  author    = {Yunho Jin and Chun-Feng Wu and David Brooks and Gu-Yeon Wei},
  title     = {$S^{3}$: Increasing {GPU} Utilization during Generative Inference for Higher Throughput},
  booktitle = {NeurIPS},
  pages     = {18015--18027},
  year      = {2023}
}

@inproceedings{zheng2023rlp,
  author    = {Zangwei Zheng and Xiaozhe Ren and Fuzhao Xue and Yang Luo and Xin Jiang and Yang You},
  title     = {Response Length Perception and Sequence Scheduling: An {LLM}-Empowered {LLM} Inference Pipeline},
  booktitle = {NeurIPS},
  pages     = {65517--65530},
  year      = {2023}
}

@article{fu2024ltr,
  author  = {Yichao Fu and Siqi Zhu and Runlong Su and Aurick Qiao and Ion Stoica and Hao Zhang},
  title   = {Efficient {LLM} Scheduling by Learning to Rank},
  journal = {arXiv preprint arXiv:2408.15792},
  year    = {2024}
}

@inproceedings{shahout2025trail,
  author    = {Rana Shahout and Eran Malach and Chunwei Liu and Weifan Jiang and Minlan Yu and Michael Mitzenmacher},
  title     = {Don't Stop Me Now: Embedding-Based Scheduling for {LLMs}},
  booktitle = {ICLR},
  year      = {2025}
}

@article{choi2025elis,
  author  = {Seungbeom Choi and Jeonghoe Goo and Eunjoo Jeon and Mingyu Yang and Minsung Jang},
  title   = {{ELIS}: Efficient {LLM} Iterative Scheduling System with Response Length Predictor},
  journal = {arXiv preprint arXiv:2505.09142},
  year    = {2025}
}

@article{zheng2026tie,
  author  = {Haoyu Zheng and Yongqiang Zhang and Fangcheng Fu and Xiaokai Zhou and Hao Luo and Hongchao Zhu and Yuanyuan Zhu and Hao Wang and Xiao Yan and Jiawei Jiang},
  title   = {Scheduling {LLM} Inference with Uncertainty-Aware Output Length Predictions},
  journal = {arXiv preprint arXiv:2604.00499},
  year    = {2026}
}

@article{wang2026robustlength,
  author  = {Jing Wang and Yu-Yang Qian and Ke Xue and Chao Qian and Peng Zhao and Zhi-Hua Zhou},
  title   = {Robust Length Prediction: A Perspective from Heavy-Tailed Prompt-Conditioned Distributions},
  journal = {arXiv preprint arXiv:2604.07931},
  year    = {2026}
}

@article{DBLP:journals/pomacs/ScullyHS18,
  author  = {Ziv Scully and Mor Harchol{-}Balter and Alan Scheller{-}Wolf},
  title   = {{SOAP}: One Clean Analysis of All Age-Based Scheduling Policies},
  journal = {Proc. ACM Meas. Anal. Comput. Syst.},
  volume  = {2},
  number  = {1},
  pages   = {16:1--16:30},
  year    = {2018}
}

@inproceedings{zhang2026maps,
  author    = {Tiancheng Zhang and Yulin Chen and Yunfeng Zhao and Shaoyuan Huang and Cheng Zhang and Xiaofei Wang},
  title     = {{MAPS}: Memory-Aware Predictive Scheduling Framework for Large Language Model Serving},
  booktitle = {ICML},
  year      = {2026}
}

@inproceedings{qin2024toolllm,
  author    = {Yujia Qin and Shihao Liang and Yining Ye and Kunlun Zhu and Lan Yan and Yaxi Lu and Yankai Lin and Xin Cong and Xiangru Tang and Bill Qian and Sihan Zhao and Lauren Hong and Runchu Tian and Ruobing Xie and Jie Zhou and Mark Gerstein and Dahai Li and Zhiyuan Liu and Maosong Sun},
  title     = {{ToolLLM}: Facilitating Large Language Models to Master 16000+ Real-World {APIs}},
  booktitle = {ICLR},
  year      = {2024}
}

@inproceedings{bai2024longbench,
  author    = {Yushi Bai and Xin Lv and Jiajie Zhang and Hongchang Lyu and Jiankai Tang and Zhidian Huang and Zhengxiao Du and Xiao Liu and Aohan Zeng and Lei Hou and Yuxiao Dong and Jie Tang and Juanzi Li},
  title     = {{LongBench}: A Bilingual, Multitask Benchmark for Long-Context Understanding},
  booktitle = {ACL},
  pages     = {3119--3137},
  year      = {2024}
}

@inproceedings{xiang2026servegen,
  author    = {Yuxing Xiang and Xue Li and Kun Qian and Yan Zhang and Wenyuan Yu and Ennan Zhai and Xin Jin and Jingren Zhou},
  title     = {{ServeGen}: Workload Characterization and Generation of Large Language Model Serving in Production},
  booktitle = {NSDI},
  pages     = {1845--1859},
  year      = {2026}
}

@article{li2024llmserving,
  author  = {Baolin Li and Yankai Jiang and Vijay Gadepally and Devesh Tiwari},
  title   = {{LLM} Inference Serving: Survey of Recent Advances and Opportunities},
  journal = {arXiv preprint arXiv:2407.12391},
  year    = {2024}
}

@inproceedings{hendrycks2021measuring,
  author    = {Dan Hendrycks and Steven Basart and Saurav Kadavath and Mantas Mazeika and Akul Arora and Ethan Guo and Collin Burns and Samir Puranik and Horace He and Dawn Song and Jacob Steinhardt},
  title     = {Measuring Coding Challenge Competence with {APPS}},
  booktitle = {NeurIPS Datasets and Benchmarks},
  year      = {2021}
}

@article{juravsky2024hydragen,
  author  = {Jordan Juravsky and Bradley C. A. Brown and Ryan Ehrlich and Daniel Y. Fu and Christopher R{\'e} and Azalia Mirhoseini},
  title   = {{Hydragen}: High-Throughput {LLM} Inference with Shared Prefixes},
  journal = {arXiv preprint arXiv:2402.05099},
  year    = {2024}
}

@misc{chiang2023vicuna,
  author  = {Wei{-}Liang Chiang and Zhuohan Li and Zi Lin and Ying Sheng and Zhanghao Wu and Hao Zhang and Lianmin Zheng and Siyuan Zhuang and Yonghao Zhuang and Joseph E. Gonzalez and Ion Stoica and Eric P. Xing},
  title   = {{Vicuna}: An Open-Source Chatbot Impressing {GPT-4} with 90\% {ChatGPT} Quality},
  year    = {2023}
}

@article{zhang2026fineserve,
  author  = {Tiancheng Zhang and Shaoyuan Huang and Mingyuan Wang and Yunfeng Zhao and Xiaofei Wang and Wenyu Wang},
  title   = {{FineServe}: A Fine-Grained Dataset and Characterization of Global {LLM} Serving Workloads},
  journal = {arXiv preprint arXiv:2607.19349},
  year    = {2026}
}

@misc{dynamo,
  author       = {{NVIDIA}},
  title        = {{NVIDIA Dynamo}: A Datacenter-Scale Distributed Inference Serving Framework},
  howpublished = {\url{https://github.com/ai-dynamo/dynamo}},
  year         = {2025}
}

@misc{llmd,
  author       = {{llm-d Authors}},
  title        = {{llm-d}: Kubernetes-Native Distributed Inference},
  howpublished = {\url{https://github.com/llm-d/llm-d}},
  year         = {2025}
}

@book{pinedo2016scheduling,
  author    = {Michael L. Pinedo},
  title     = {Scheduling: Theory, Algorithms, and Systems},
  publisher = {Springer},
  year      = {2016}
}

@INPROCEEDINGS{OnlineContext,
  author={Gao, Bin and He, Zhuomin and Yao, Yizhen and Lou, Zhanzhi Lou and Zhou, Zhi and Wong, Weng-Fai},
  booktitle={IEEE INFOCOM}, 
  title={Online Context Caching for Distributed Large Language Models Serving}, 
  year={2025},
  pages={1-10},
}

@misc{sharegpt,
  author = {{RyokoAI}},
  title = {{ShareGPT} Datasets: {RyokoAI/ShareGPT52K}},
  year = {2023},
  howpublished = {\url{https://huggingface.co/datasets/RyokoAI/ShareGPT52K}},
  note = {Accessed: 2026-05-16}
}
\bibliographystyle{IEEEtran}

\end{document}